\documentclass[aps,prl,reprint,groupedaddress]{revtex4-2}

\usepackage{braket}
\usepackage{bm}
\usepackage{graphicx}
\usepackage{amsmath,amssymb}
\usepackage{diagbox}

\begin{document}

\title{Quantized Thermoelectric Transport from Landau-Level-Like Andreev Spectra}

\author{Cheng Chen$^{1}$}
\thanks{These authors contributed equally to this work.}
\author{Qing Yan$^{1}$}
\thanks{These authors contributed equally to this work.}
\author{Hua Jiang$^{1}$}\email{jianghuaphy@fudan.edu.cn}
\author{X. C. Xie$^{1,2,3}$}
\affiliation{$^{1}$Interdisciplinary Center for Theoretical Physics and Information Sciences (ICTPIS), Fudan University, Shanghai 200433, China}
\affiliation{$^{2}$International Center for Quantum Materials, School of Physics, Peking University, Beijing 100871, China}
\affiliation{$^{3}$Hefei National Laboratory, Hefei 230088, China}

\date{\today}

\begin{abstract}
Landau levels in a two-dimensional electron gas combine a flat bulk spectrum with quantized Hall transport.
Here we show that Landau-level-like Andreev spectra can emerge in a Kitaev Josephson junction array and give rise to a quantized thermoelectric response. 
Under a transverse temperature difference $\Delta T_y$, the work extracted per cycle of the superconducting phase difference $\varphi$ approaches $k_B\ln 2\,\Delta T_y$.
The quantization originates from the pumping of a quantized entropy of $k_B\ln 2$, as $\varphi$ shifts the spatial position of the Andreev states from the hot edge to the cold edge during each phase cycle.
The same process realizes a phase-driven quantum Carnot engine that simultaneously attains maximal efficiency and the maximal extractable work per fermionic mode.

\end{abstract}

\maketitle

\textit{Introduction}--Landau levels (LLs) form in a two-dimensional electron gas under a strong perpendicular magnetic field~\cite{Landau1965} and carry a quantized transport signature~\cite{Klitzing1980}. When the Fermi energy lies between two LLs, a voltage difference between opposite edges drives a longitudinal current, with the Hall conductance quantized in integer multiples of $e^2/h$~\cite{Halperin1982,Thouless1982}. Landau-level spectra also emerge in other physical systems, including electrons in strain-induced pseudomagnetic fields~\cite{Guinea2009,Levy2010}, cold atoms in laser-induced synthetic gauge fields~\cite{Chalopin2020}, and photonic~\cite{Rechtsman2012,Barczyk2024} and acoustic crystals~\cite{Brendel2017,Wen2019}. These systems all exhibit nearly flat energy-momentum spectra.

In a superconducting Josephson junction (JJ), Andreev bound states (ABSs)~\cite{Andreev1966} can carry supercurrent~\cite{Nichele2020}, with discrete subgap energies that depend on the superconducting phase difference $\varphi$~\cite{Kulik1970,Beenakker1992,Kwon2003}. Can this energy--phase relation support Landau-level-like spectra, with phase replacing momentum as the spectral parameter? By analogy, one may expect a quantized transport response in such a system. In equilibrium, the ABS occupations follow a Fermi distribution with no independently tunable quasiparticle chemical potential~\cite{Bardeen1957,Zazunov2005}. 
Could a temperature difference instead induce a quantized transport response by changing the ABS occupations?

Thermoelectric transport driven by a temperature difference can convert heat into work and is naturally described within the quantum heat engine framework~\cite{Quan2007,Chand2026,Whitney2014}. In a cyclic quantum heat engine, work is performed through changes in the energy levels of the working medium, while heat is exchanged through changes in their occupations~\cite{Ronagel2016,vonLindenfels2019,Zhang2022,Li2025,Peterson2019,Aamir2025,Uusnkki2026}. 
In a JJ, ABSs can serve as the working medium in a quantum heat engine, as their energies and occupations can be controlled by the superconducting phase difference and temperature, respectively.

In this Letter, we show that Landau-level-like ABS spectra can emerge in a Kitaev Josephson junction array. We construct a two-dimensional (2D) array of weakly coupled one-dimensional (1D) Kitaev JJs with a pairing-momentum gradient. The resulting spectra exhibit position--phase locked LL-like bands, including flat branches inside the bulk and dispersive branches near opposite edges. 
Under a transverse temperature difference $\Delta T_y$, the work $W_x$ done on the ABSs per phase cycle equals $-k_B\ln2\,\Delta T_y$ in the low-temperature, large-array limit. This quantization reflects an entropy transfer of $k_B\ln2$ across the array per cycle. Finally, in this limit, quasistatic phase cycling realizes a quantum Carnot engine that reaches Carnot efficiency and extracts the maximum work per fermionic mode.

\begin{figure*}
    \includegraphics[scale=0.5]{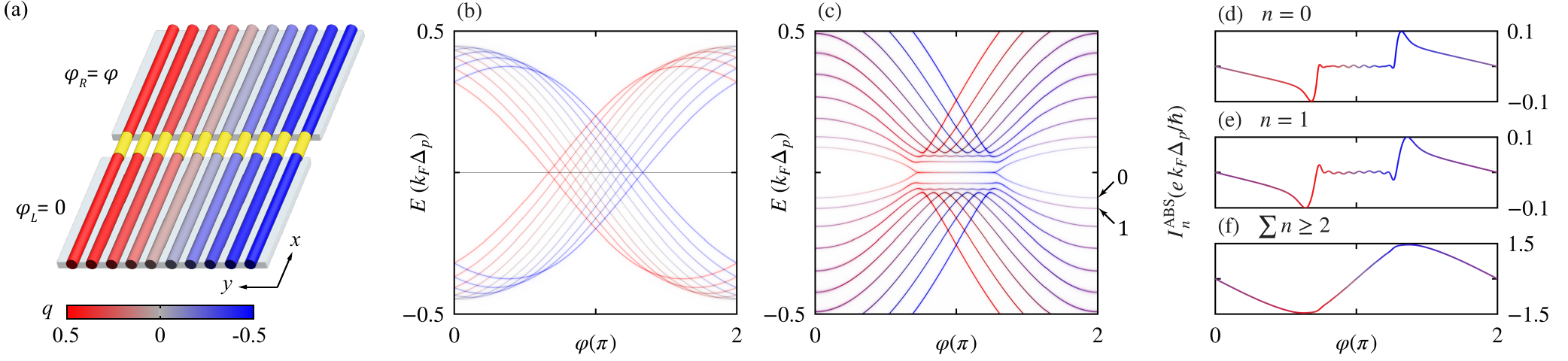}
    \caption{\label{fig:1}(a) A 2D Kitaev JJ array with a transverse pairing-momentum gradient.
(b),(c) ABS spectra in the normal region for $t_y=0$ and $2.1$, respectively. Colors encode transverse position from left (red) to right (blue).
(d)--(f) Zero-temperature Josephson currents from (d) the $n=0$ mode, (e) the $n=1$ mode, and (f) all remaining ABS modes combined, for $t_y=2.1$. 
Parameters: $e=\hbar=m=\Delta_p=1$, $\mu=5$, $k_F=\sqrt{2m\mu}$, $N_y=10$, and $q_0=0.5$.}
\end{figure*}
\begin{table}[ht]
\caption{\label{table:1}%
Comparison between the quantum Hall system and the JJ array
with LL-like ABSs.
}
\begin{ruledtabular}
\setlength{\tabcolsep}{3pt}
\renewcommand{\arraystretch}{1.4}
\begin{tabular}{lcc}
 & Quantum Hall & JJ with LL-like ABSs \\
\colrule
Spectrum
 & $E_n(k_x)$
 & $E_n(\varphi)$ \\

Locking
 & position--momentum
 & position--phase \\

Integral
 & $I_x=-\frac{e}{2\pi}\sum_n\!\int f_n v_n\mathrm{d}k_x$
 & $W_x=-\frac{\hbar}{2e}\sum_n\!\oint I_n\mathrm{d}\varphi$ \\

Quantization& $\sigma_{xy}=\frac{I_x}{\Delta V_y}=\nu\frac{e^2}{h}$
 & $\frac{W_x}{\Delta T_y}=-k_B\ln 2$ \\

Pump
 & charge $\nu e$
 & entropy $k_B\ln 2$ \\
\end{tabular}
\end{ruledtabular}
\end{table}
\textit{Landau-Level-Like ABS Spectra}--One characteristic feature of Landau levels is position--momentum locking~\cite{Kane2002,Grushin2016}, in which eigen-wavefunctions with different momenta localize at different positions in space. By analogy, to realize position--phase locking in ABS energy-phase relation~\cite{Banerjee2023}, we construct the 2D JJ array shown in Fig.~\ref{fig:1}(a). The array consists of $N_y$ 1D JJs formed by Kitaev chains~\cite{Kitaev2001}, each characterized by a finite pairing momentum $2q_j$, where $j$ labels its transverse position.
In such a JJ, the $E(\varphi)$ relation of the ABS exhibits a topologically protected zero-energy crossing at $\varphi_0$~\cite{Kwon2003,Pientka2013}. Introducing finite-momentum pairing in the superconducting (SC) regions shifts $\varphi_0$~\cite{Scharf2021,Davydova2022} by an amount that grows with $q$ [Fig.~\ref{fig:1}(b)]. By varying $q$ across the array, we therefore lock $\varphi_0$ to the transverse position $j$, establishing the desired position--phase locking. The left SC region of the $j$th 1D Kitaev JJ has the Hamiltonian~\cite{Takasan2022}
\begin{eqnarray}
\label{eq:h}
    h_{1D}^{LS}(q_j)&=&\sum_{k_x}\psi_{k_x}^\dagger\left(\frac{\hbar^2k_x^2}{2m}-\mu\right)\psi_{k_x}\nonumber
    \\
    &+&\frac{1}{2}\sum_{k_x}\left[\psi_{k_x+q_j}^\dagger (k_x\Delta_p)\psi_{-k_x+q_j}^\dagger+\mathrm{H.c.}\right],
\end{eqnarray}
where $k_x$ is the momentum along the chain, $m$ the effective mass, $\hbar$ the reduced Planck constant, $\mu$ the chemical potential, and $\Delta_p$ the constant part of the Kitaev pairing potential. For $q_j$, we choose the linear profile $q_j=2q_0\left[j-(N_y+1)/2\right]/(N_y-1)$, with $j=1,\ldots,N_y$, so that $q_j$ varies uniformly from $-q_0$ to $q_0$ across the array.

We consider the short-junction limit with phase difference $\varphi$, in which the central region is a single layer whose Hamiltonian coincides with the normal part of $h_{1D}^{LS}(q_j)$. All numerical results are obtained from the corresponding tight-binding Hamiltonians by the non-equilibrium Green's function method, with details provided in Secs.~II--IV of the Supplemental Material (SM), which includes Refs.~\cite{Lee1981,Cheng2021,Mao2024,Jauho1994,Fu2009,Stafford2016,Beenakker1992}.

Figure~\ref{fig:1}(b) illustrates the position--phase locking in the absence of inter-chain coupling ($t_y=0$), with the colors encoding both $q_j$ and the transverse position $j$.
We then introduce finite $t_y$, two orders of magnitude weaker than the longitudinal hopping.
This coupling hybridizes ABS branches with opposite slopes on neighboring chains, suppressing their dispersion (see Sec.~I of the SM). The resulting LL-like spectra in Fig.~\ref{fig:1}(c) feature a nearly flat zero-energy band formed by the $n=0$ ABS mode.
The color variation along the $n=0,1$ LL-like bands reveals that the spatial center of the ABSs shifts from $j=N_y$ to $j=1$ as the phase difference increases, demonstrating the preserved position--phase locking.

The LL-like ABS spectra obtained above share several characteristic features with quantum Hall LLs, including flattened bulk bands and position-parameter locking. These spectral similarities are summarized in Table~\ref{table:1} (rows ``Spectrum'' and ``Locking''). Based on these similarities, we further explore the analogy in their transport responses.

The Josephson current contributed by the $n$th ABS mode is given by (see Sec.~V of the SM)
\begin{eqnarray}
    I_n(\varphi)=-\frac{e}{\hbar}\sum_{\alpha=\pm}
    f_n^\alpha(\varphi)
    \frac{\partial E_n^\alpha(\varphi)}{\partial\varphi},
    \label{eq:I_ABS}
\end{eqnarray}
where $E_n^\pm=\pm E_n$ are the energies of the two particle--hole-related branches and $f_n^\pm$ are their respective occupation probabilities. This relation is analogous to the group velocity $v_n^{\mathrm{QH}}(k_x)=\hbar^{-1}\partial E_n^{\rm QH}/\partial k_x$ of the $n$th LL. We plot the current--phase relation for the $n=0$ and $n=1$ ABS modes in Figs.~\ref{fig:1}(d) and (e). The flattened regions contribute almost no Josephson current, while the dispersive regions give rise to pronounced current contributions. Remarkably, the ABSs contributing negative and positive Josephson currents are spatially localized near the left and right boundaries, respectively. This spatial separation of opposite Josephson-current contributions resembles the counter-propagating quantum Hall edge states localized at opposite boundaries. 

\begin{figure*}
    \includegraphics[scale=0.5]{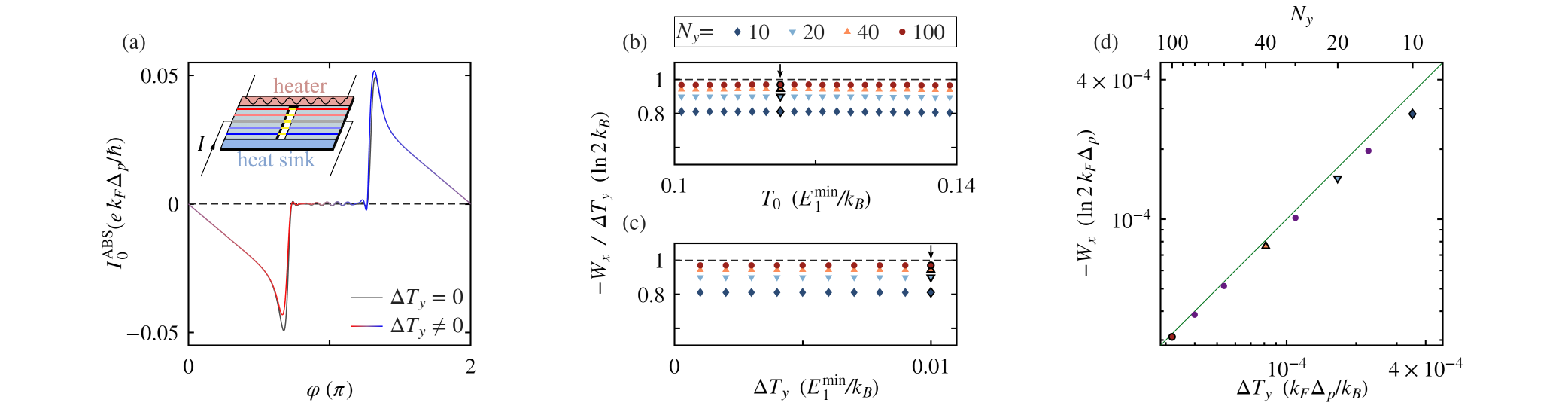}
    \caption{\label{fig:2} (a) Current--phase relations of the $n=0$ ABS mode with and without a transverse temperature bias $\Delta T_y$. Inset: device schematic.
(b),(c) $-W_x/\Delta T_y$ versus $T_0$ and $\Delta T_y$, respectively.
(d) Extracted work $-W_x$ versus $\Delta T_y$ for different $N_y$ (top axis).
The green line indicates the quantized relation $-W_x=k_B\ln2\,\Delta T_y$.
Parameters: $T_0=0.11E_1^\mathrm{min}/k_B$ and $\Delta T_y=0.2E_1^\mathrm{min}/k_B$ in (a), $\Delta T_y=0.01E_1^\mathrm{min}/k_B$ in (b), (d) and $T_0=0.115E_1^\mathrm{min}/k_B$ in (c), (d), where $E_1^\mathrm{min}=1/(N_y-1)$. Other parameters as in Fig.~\ref{fig:1}(c).}
\end{figure*}

\textit{Thermoelectric Transport Quantization}--The hallmark of the quantum Hall effect is its quantized transport response~\cite{Klitzing1980,Laughlin1981}. As summarized in the last three rows of the quantum Hall column in Table~\ref{table:1}, the quantum Hall current is given by $I_x^\mathrm{QH}=-\frac{e}{2\pi}\sum_n\int f_nv_n^\mathrm{QH}\mathrm{d}k_x$, where $f_n(k_x)$ is the occupation probability of the state $(n,k_x)$. The flat bulk LLs carry negligible longitudinal current, whereas the dispersive edge states carry currents in opposite directions at opposite boundaries. Under a transverse voltage bias $\Delta V_y$, the imbalance between these edge currents gives rise to the net current $I_x^\mathrm{QH}$, yielding the quantized Hall conductance $\sigma_{xy}=I_x^\mathrm{QH}/\Delta V_y=\nu e^2/h$~\cite{Halperin1982,Buttiker1988}. 

We extend these transport analogies to our JJ system (Table~\ref{table:1}, rows ``Integral'' and ``Quantization''). First, integrating the Josephson current over the phase difference $\varphi$ yields the work~\cite{tinkham2004introduction,Scharf2020}
\begin{eqnarray}
\label{eq:W_x}
    W_x=-\frac{\hbar}{2e}\sum_n\oint I_n(\varphi)\mathrm{d}\varphi,
\end{eqnarray}
which serves as the counterpart of the quantum Hall current $I_x^\mathrm{QH}$. This motivates the exploration of whether $W_x$ can exhibit a quantized response to an external bias, analogous to the quantum Hall conductance. A key distinction, however, lies in how the occupations of the contributing states are controlled. In the quantum Hall regime, a voltage bias $\Delta V_y$ establishes an electrochemical-potential imbalance between opposite edges. In contrast, the ABS occupations in an equilibrium Josephson junction are defined relative to the superconducting condensate, without an independently tunable quasiparticle chemical potential~\cite{Bardeen1957,Zazunov2005}. We therefore consider a transverse temperature bias $\Delta T_y$ to induce an occupation imbalance between spatially separated ABSs and investigate whether the resulting response $W_x/\Delta T_y$ can become quantized.

Remarkably, both numerical calculations and thermodynamic analysis show that $W_x/\Delta T_y$ is quantized to $-k_B\ln2$. Figure~\ref{fig:2}(a) illustrates how a transverse temperature bias $\Delta T_y$ at a background temperature $T_0$ generates a finite net work $W_x$. In the low-temperature regime $T_0\ll E_1^\mathrm{min}/k_B$, in which $E_1^\mathrm{min}\propto(N_y-1)^{-1}$ is the LL-like gap between $n=0$ and $n=1$ ABS modes, the occupations of higher ABS modes ($n\geq1$) remain nearly unchanged.
Although these modes carry finite Josephson currents [Figs.~\ref{fig:1}(e) and (f)], their contributions to the work over a complete phase cycle are negligible.
The net work therefore originates predominantly from the $n=0$ ABS mode. The corresponding current--phase relation exhibits two extrema of opposite sign, localized at opposite edges [Fig.~\ref{fig:2}(a)], while the flat band between them carries almost no current. The transverse temperature difference $\Delta T_y$ changes the relative weighting of these two current peaks, resulting in a finite net work $W_x$ upon integration. 
For fixed $N_y$, $W_x/\Delta T_y$ remains nearly constant over the ranges shown in Figs.~\ref{fig:2}(b) and (c). As $N_y$ increases with $k_BT_0/E_1^\mathrm{min}$ and $k_B\Delta T_y/E_1^\mathrm{min}$ held fixed, $W_x/\Delta T_y$ approaches $-k_B\ln2$ [Fig.~\ref{fig:2}(d)]. 

\begin{figure}[ht]
    \includegraphics[scale=0.5]{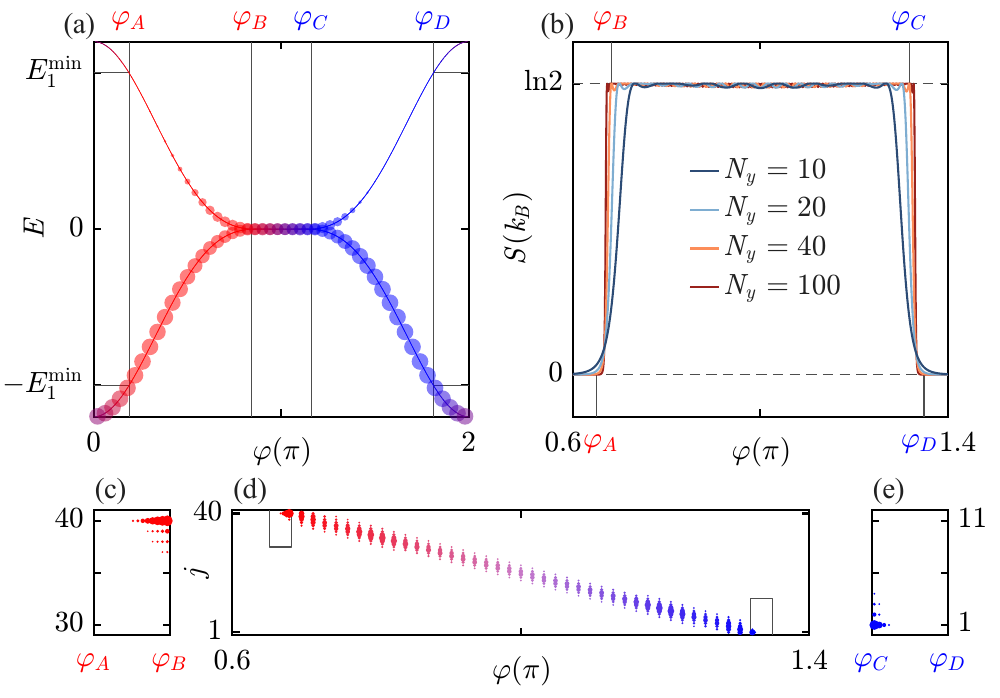}
    \caption{\label{fig:3} (a) Schematic evolution of the two branches of the $n=0$ ABS mode under a transverse temperature bias.
Marker size and color encode occupation and position, respectively.
$\varphi_A$ and $\varphi_D$ mark $|E|=E_1^{\min}$,
while $\varphi_B$ and $\varphi_C$ delimit the zero-energy region.
(b) Entropy $S(\varphi)$ for different $N_y$.
(d) Spatial distribution of the positive-energy branch
($N_y=40$), with close-ups of the (c) hot and (e) cold edges.
$T_0=\Delta T_y=0.1E_1^{\min}/k_B$.
Other parameters as in Fig.~\ref{fig:2}(d).}
\end{figure}

\textit{Quantized Entropy Pump}--To elucidate the microscopic origin of the quantization $W_x/\Delta T_y=-k_B\ln2$, we focus on the $n=0$ ABS mode, which carries quantized entropy across the sample. Figure~\ref{fig:3}(a) shows its two particle--hole-related branches. The entropy of each ABS mode is given by (see Sec.~V of the SM)
\begin{eqnarray}
\label{eq:S}
    S_n(\varphi)=&-&k_B\{
    f_n(\varphi)\ln f_n(\varphi)\nonumber
    \\
    &+&[1-f_n(\varphi)]\ln[1-f_n(\varphi)]\}.
\end{eqnarray}
Here, $f_n(\varphi)\equiv f_n^+(\varphi)$ is the occupation probability of the $n$th ABS mode in local thermal equilibrium, and is extracted from the non-equilibrium Green's functions (see Sec.~V of the SM). As shown in Fig.~\ref{fig:3}(b), the numerically calculated entropy exhibits a plateau at $S_\mathrm{max}=k_B\ln2$ over the interval $[\varphi_B,\varphi_C]$ for different values of $N_y$. Here, $\varphi_B$ and $\varphi_C$ mark the beginning and end of the $n=0$ Landau-like level, respectively. Throughout this interval, the entropy remains constant because the zero-energy mode has occupation probability $f_n(\varphi)=1/2$, regardless of the local temperature varying from $T_h=T_0+\Delta T_y/2$ to $T_l=T_0-\Delta T_y/2$. Meanwhile, as shown in Fig.~\ref{fig:3}(d), the spatial distribution of the corresponding $n=0$ ABS mode evolves continuously from one edge of the sample at $\varphi_B$ to the opposite edge at $\varphi_C$. This evolution therefore pumps a quantized entropy of $k_B\ln2$ from the hot edge to the cold edge. 

To establish the connection between this entropy pump and the quantized thermoelectric response, we examine the heat exchanged during a complete phase cycle. In this cycle, the ABSs serve as the working medium of a quantum heat engine, absorbing heat from the hot reservoir and releasing heat to the cold reservoir.
The differential heat absorbed by the ABSs is given by~\cite{pathriaStatisticalMechanics2011,Quan2007}
\begin{eqnarray}
\mathrm{d}Q=\frac12\sum_{n,\alpha=\pm}E_n^\alpha\mathrm{d}f_n^\alpha=\sum_nT_n\mathrm{d}S_n.
\end{eqnarray}
Here, $T_n(\varphi)$ denotes the effective local temperature of the $n$th ABS mode, extracted from its occupation probability (see Sec.~V of the SM).
The first equality follows from the definition of heat in quantum thermodynamics, while the second follows from Eq.~(\ref{eq:S}). The intervals $[\varphi_A,\varphi_B]$ and $[\varphi_C,\varphi_D]$ correspond to isothermal processes: the ABSs are localized near opposite edges [Figs.~\ref{fig:3}(c) and (e)], whose local temperatures approach those of the hot and cold reservoirs, $T_h$ and $T_l$, respectively. The entropy increase from 0 to $k_B\ln 2$ along $[\varphi_A,\varphi_B]$ therefore corresponds to heat absorption from the hot reservoir,
\begin{equation}
    Q_{A\to B}=(k_B\ln2-0) T_h,
\end{equation}
while the entropy decrease from $k_B\ln2$ to 0 along $[\varphi_C,\varphi_D]$ corresponds to heat release to the cold reservoir,
\begin{equation}
    Q_{C\to D}=(0-k_B\ln2) T_l.
\end{equation}
The entropy remains zero over $[\varphi_D,\varphi_A]$ and constant over $[\varphi_B,\varphi_C]$. Since the entropy does not change in either interval, both processes involve no heat exchange, $Q_{D\to A}=Q_{B\to C}=0$. Therefore, over a complete $\varphi$ cycle, the net work is given by
\begin{eqnarray}
    W_x&=&-(Q_{A\to B}+Q_{C\to D})\nonumber
    \\
    &=&-k_B\ln 2\,(T_h-T_l)
    =-k_B\ln2\,\Delta T_y.
\end{eqnarray}
In brief, in the whole $\varphi$ cycle, entropy increases at the hot edge, is transported across the sample by the evolution of the ABSs, and decreases at the cold edge. The process therefore pumps a quantized entropy of $k_B\ln2$ across the sample per cycle, leading to quantized $W_x/\Delta T_y=-k_B\ln2$.

\begin{figure}[b]
    \includegraphics[scale=0.5]{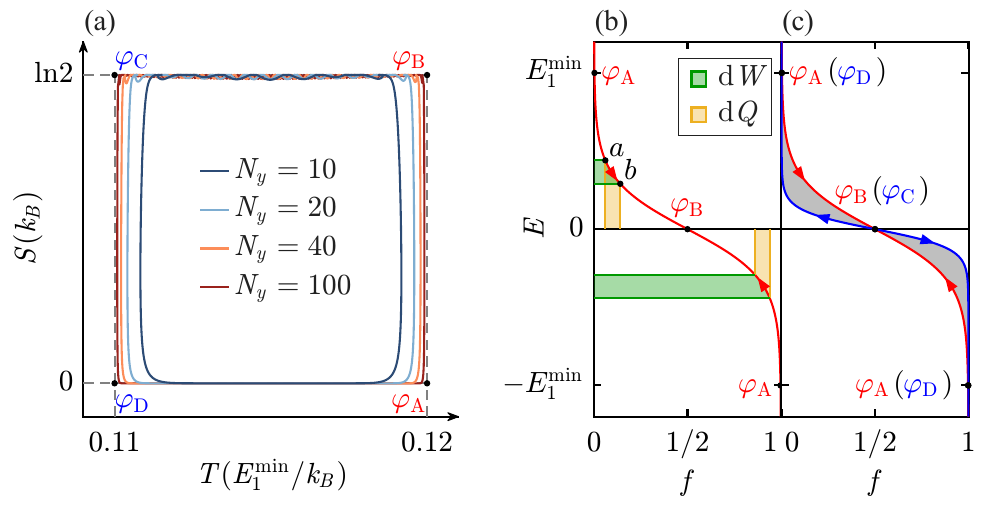}
    \caption{\label{fig:4}
(a) $S$--$T$ diagrams for different $N_y$.
Dashed lines indicate the ideal Carnot cycle.
At zero energy, $T$ is inferred from $f(\delta E)$
for small finite $\delta E$.
Parameters as in Fig.~\ref{fig:2}(d).
(b),(c) $E$--$f$ schematic diagrams for the hot isothermal stroke
and a full cycle, respectively.
In (b), green and yellow shading represent
$\mathrm{d}W_x$ and $\mathrm{d}Q$, respectively.
}
\end{figure}

\textit{Quantum Carnot Engine}--The evolution of the ABSs over a complete $\varphi$ cycle realizes a quantum Carnot engine. Figure~\ref{fig:4}(a) shows the numerically calculated entropy--temperature ($S$--$T$) trajectories over a complete $\varphi$ cycle. For large $N_y$, the effective temperatures during the two isothermal processes approach the reservoir temperatures $T_h$ and $T_l$, respectively. The $S$--$T$ diagram consists of two isothermal processes, $[\varphi_A,\varphi_B]$ and $[\varphi_C,\varphi_D]$, and two adiabatic processes, $[\varphi_D,\varphi_A]$ and $[\varphi_B,\varphi_C]$. 
The full cycle realizes a quantum Carnot engine that reaches the Carnot efficiency,
\begin{eqnarray}
    \eta=-\frac{W_x}{Q_h}=1-\frac{T_l}{T_h},
\end{eqnarray}
where $W_x$ is the work done on the system and $Q_h\equiv Q_{A\to B}$ is the heat absorbed from the hot reservoir. 

We now examine the microscopic mechanism of heat-to-work conversion in our system. The differential work performed on the ABSs is given by
\begin{eqnarray}
    \mathrm{d}W_x
    =-\frac{\hbar}{2e}\sum_n I_n\mathrm{d}\varphi
    =\frac12\sum_{n,\alpha=\pm} f_n^\alpha\mathrm{d}E_n^\alpha.
\end{eqnarray}
The first expression gives the differential work in Eq.~(\ref{eq:W_x}), while the second follows from Eq.~(\ref{eq:I_ABS}) and agrees with the quantum-thermodynamic definition of work~\cite{Quan2007}.
The internal energy is given by~\cite{Quan2007,Fu2009}
\begin{eqnarray}
    U(\varphi)=\frac12\sum_{n,\alpha=\pm} f_n^\alpha(\varphi)E_n^\alpha(\varphi)+\mathrm{const.}
\end{eqnarray}
The first law of thermodynamics, $\mathrm{d}U=\mathrm{d}W_x+\mathrm{d}Q$, thus holds for each $\varphi$.
Figure~\ref{fig:4}(b) shows the $E$--$f$ diagram of the $n=0$ ABS mode during the isothermal interval $[\varphi_A,\varphi_B]$. For example, as the system evolves from $a$ to $b$, for the positive-energy branch, $f$ increases while $E$ decreases, delivering work to the surroundings while absorbing heat from the hot reservoir. For the negative-energy branch, $f$ decreases while $E$ increases, work is done on the system and heat is absorbed from the hot reservoir, while the total internal energy increases. The full cyclic $E$--$f$ trajectories are shown in Fig.~\ref{fig:4}(c). Accounting for particle--hole redundancy, half the sum of the two shaded areas gives the extracted work $-W_x=k_B\ln2\,\Delta T_y$ in the ideal limit.

Our system offers distinct advantages as a quantum heat engine. Unlike previous implementations that employ effective temperatures determined by both energy-level spacings and occupations~\cite{vonLindenfels2019, Zhang2022, Li2025, Peterson2019}, our engine operates between two thermal reservoirs maintained at fixed physical temperatures $T_h$ and $T_l$. Compared with previous Josephson heat engines that require additional control of thermal contacts~\cite{Vischi2019} or temperature~\cite{Scharf2020}, our engine operates solely by cycling the superconducting phase difference $\varphi$, and can attain Carnot efficiency. 
Furthermore, our engine extracts the maximum work per cycle permitted by the entropy of a single fermionic mode. For a reversible Carnot cycle with a single fermionic mode as the working medium, the extracted work satisfies
\begin{eqnarray}
    -W_x=(T_h-T_l)\Delta S\le k_B\ln2\,\Delta T_y,
\end{eqnarray}
where $\Delta S$ is the entropy absorbed during the hot isothermal stroke. The $n=0$ ABS mode spans the full entropy range of a single fermionic mode, from $0$ to $k_B\ln2$, thereby saturating this bound in the ideal limit.

\textit{Discussion and conclusion}--Experimental realization of our system requires three ingredients: 1D Kitaev chains, a 2D JJ array, and spatially varying finite-momentum pairing. Phase-controllable 1D Kitaev chains have been realized with semiconductor quantum dots~\cite{tenHaaf2025,Bordin2026}.
A 2D JJ array can be formed by connecting nanowire junctions in parallel~\cite{Ueda2019,RoussetZenou2025,Matsuo2022}. Finite pairing momentum $2q$ can arise from the interplay of an in-plane Zeeman field and Rashba spin--orbit coupling (SOC)~\cite{Hart2017,Banerjee2023a,Yuan2021,Yuan2022}, and non-uniform pairing momentum could be generated by spatially varying SOC~\cite{Aoyama2012}.

In summary, we reveal a distinct quantized thermoelectric response in superconducting Josephson systems. We show that a transverse pairing-momentum gradient in a 2D Kitaev JJ array produces LL-like ABS spectra, with the associated supercurrent vanishing in the bulk and flowing near the two edges. Under a transverse temperature difference $\Delta T_y$, the ratio $W_x/\Delta T_y$ approaches $-k_B\ln 2$. We identify the microscopic origin of this quantization as the phase-driven transfer of a quantized entropy between the two edges, which also enables a quantum Carnot heat engine controlled solely by the superconducting phase difference. Our findings thus reveal a fundamental connection between LL-like Andreev spectra and quantized entropy transport. Altogether, these results establish a new mechanism for quantized thermoelectric transport in superconducting systems and offer new opportunities for future quantum heat engines.

\textit{Acknowledgments}--We thank Qian Niu, Robert Joynt, Noah F. Q. Yuan, Liang Du, and Zi-Qian Zhou for fruitful discussions. This work was financially supported by the National Key R\&D Programme of China (Grant Nos. 2024YFA1409003 and 2022YFA1403700), National Natural Science Foundation of China (Grant No. 12350401), the Shanghai Science and Technology Innovation Action Plan (Grant No. 24LZ1400800), Quantum Science and Technology-National Science and Technology Major Project (Grant No. 2021ZD0302400), and the China Postdoctoral Science Foundation (Grant No. 2024M760491). 

\textit{Data availability}--The numerical data supporting the findings of this study are available from the authors upon reasonable request.

\bibliography{references}

@PREAMBLE{
 "\providecommand{\noopsort}[1]{}" 
 # "\providecommand{\singleletter}[1]{#1}%" 
}

@article{Kitaev2001,
  title = {Unpaired {Majorana} fermions in quantum wires},
  volume = {44},
  issn = {1468-4780},
  url = {https://doi.org/10.1070/1063-7869/44/10S/S29},
  doi = {10.1070/1063-7869/44/10S/S29},
  number = {10S},
  journal = {Phys. Usp.},
  publisher = {Uspekhi Fizicheskikh Nauk (UFN) Journal},
  author = {Kitaev, A. {Yu.}},
  year = {2001},
  month = Oct,
  pages = {131--136},
}

@article{Takasan2022,
  title = {Supercurrent-induced topological phase transitions},
  volume = {106},
  pages = {014508},
  issn = {2469-9969},
  url = {https://doi.org/10.1103/PhysRevB.106.014508},
  doi = {10.1103/PhysRevB.106.014508},
  number = {1},
  journal = {Phys. Rev. B},
  publisher = {American Physical Society (APS)},
  author = {Takasan, Kazuaki and Sumita, Shuntaro and Yanase, Youichi},
  year = {2022},
  month = jul,
}

@article{Mao2024,
  title = {Universal Spin Superconducting Diode Effect from Spin-Orbit Coupling},
  volume = {132},
  pages = {216001},
  issn = {1079-7114},
  url = {https://doi.org/10.1103/PhysRevLett.132.216001},
  doi = {10.1103/PhysRevLett.132.216001},
  number = {21},
  journal = {Phys. Rev. Lett.},
  publisher = {American Physical Society (APS)},
  author = {Mao, Yue and Yan, Qing and Zhuang, Yu-Chen and Sun, Qing-Feng},
  year = {2024},
  month = May,
}

@article{Lee1981,
  title = {Simple scheme for surface-band calculations. {II}. {The} {Green}'s function},
  volume = {23},
  issn = {0163-1829},
  url = {https://doi.org/10.1103/PhysRevB.23.4997},
  doi = {10.1103/PhysRevB.23.4997},
  number = {10},
  journal = {Phys. Rev. B},
  publisher = {American Physical Society (APS)},
  author = {Lee, D. H. and Joannopoulos, J. D.},
  year = {1981},
  month = May,
  pages = {4997--5004},
}

@incollection{Beenakker1992,
  title = {The superconducting quantum point contact},
  isbn = {9780124096608},
  url = {https://doi.org/10.1016/B978-0-12-409660-8.50051-1},
  doi = {10.1016/B978-0-12-409660-8.50051-1},
  booktitle = {Nanostructures and Mesoscopic Systems},
  editor = {Kirk, Wiley P. and Reed, Mark A.},
  publisher = {Academic Press},
  address = {San Diego},
  author = {Beenakker, C. W. J. and van Houten, H.},
  year = {1992},
  pages = {481--497},
}

@book{tinkham2004introduction,
  author = {Tinkham, Michael},
  day = {14},
  edition = {2nd},
  address = {Mineola, NY},
  howpublished = {Paperback},
  isbn = {0486435032},
  month = jun,
  publisher = {Dover Publications},
  title = {Introduction to Superconductivity},
  url = {http://www.worldcat.org/isbn/0486435032},
  year = {2004},
}

@article{Klitzing1980,
  title = {New Method for High-Accuracy Determination of the Fine-Structure Constant Based on Quantized {Hall} Resistance},
  volume = {45},
  issn = {0031-9007},
  url = {https://doi.org/10.1103/PhysRevLett.45.494},
  doi = {10.1103/PhysRevLett.45.494},
  number = {6},
  journal = {Phys. Rev. Lett.},
  publisher = {American Physical Society (APS)},
  author = {von Klitzing, K. and Dorda, G. and Pepper, M.},
  year = {1980},
  month = Aug,
  pages = {494--497},
}

@article{Laughlin1981,
  title = {Quantized {Hall} conductivity in two dimensions},
  volume = {23},
  issn = {0163-1829},
  url = {https://doi.org/10.1103/PhysRevB.23.5632},
  doi = {10.1103/PhysRevB.23.5632},
  number = {10},
  journal = {Phys. Rev. B},
  publisher = {American Physical Society (APS)},
  author = {Laughlin, R. B.},
  year = {1981},
  month = May,
  pages = {5632--5633},
}

@book{pathriaStatisticalMechanics2011,
  title = {Statistical Mechanics},
  author = {Pathria, R. K. and Beale, Paul D.},
  year = {2011},
  edition = {3rd},
  publisher = {Academic Press},
  address = {Amsterdam},
  isbn = {978-0-12-382188-1},
  langid = {english},
  lccn = {QC174.8 .P38 2011},
}

@article{Quan2007,
  title = {Quantum thermodynamic cycles and quantum heat engines},
  volume = {76},
  pages = {031105},
  issn = {1550-2376},
  url = {https://doi.org/10.1103/PhysRevE.76.031105},
  doi = {10.1103/PhysRevE.76.031105},
  number = {3},
  journal = {Phys. Rev. E},
  publisher = {American Physical Society (APS)},
  author = {Quan, H. T. and Liu, Yu-xi and Sun, C. P. and Nori, Franco},
  year = {2007},
  month = sep,
}

@article{Chand2026,
  title = {Spin-Based Quantum Energy Devices: From Quantum Thermal Machines to Quantum Batteries},
  volume = {28},
  issn = {1099-4300},
  url = {https://doi.org/10.3390/e28040396},
  doi = {10.3390/e28040396},
  number = {4},
  journal = {Entropy},
  publisher = {MDPI AG},
  author = {Chand, Suman and Grazi, Riccardo and Traverso Ziani, Niccolò and Ferraro, Dario},
  year = {2026},
  month = Apr,
  pages = {396},
}

@article{Ronagel2016,
  title = {A single-atom heat engine},
  volume = {352},
  issn = {1095-9203},
  url = {https://doi.org/10.1126/science.aad6320},
  doi = {10.1126/science.aad6320},
  number = {6283},
  journal = {Science},
  publisher = {American Association for the Advancement of Science (AAAS)},
  author = {Roßnagel, Johannes and Dawkins, Samuel T. and Tolazzi, Karl N. and Abah, Obinna and Lutz, Eric and Schmidt-Kaler, Ferdinand and Singer, Kilian},
  year = {2016},
  month = Apr,
  pages = {325--329},
}

@article{Li2025,
  title = {Experimental demonstration of single-spin {Stirling} engine cycles with enhanced efficiency},
  volume = {111},
  pages = {L010203},
  issn = {2469-9934},
  url = {https://doi.org/10.1103/PhysRevA.111.L010203},
  doi = {10.1103/PhysRevA.111.L010203},
  number = {1},
  journal = {Phys. Rev. A},
  publisher = {American Physical Society (APS)},
  author = {Li, P.-D. and Ding, G.-Y. and Zhang, J.-Q. and Yuan, Q. and Dai, S.-Q. and Cui, T.-H. and Zhou, F. and Chen, L. and Zhong, Q. and Jing, H. and {\"O}zdemir, {\c{S}}. K. and Feng, M.},
  year = {2025},
  month = Jan,
}

@article{Zhang2022,
  title = {Dynamical control of quantum heat engines using exceptional points},
  volume = {13},
  pages = {6225},
  issn = {2041-1723},
  url = {https://doi.org/10.1038/s41467-022-33667-1},
  doi = {10.1038/s41467-022-33667-1},
  number = {1},
  journal = {Nat. Commun.},
  publisher = {Springer Science and Business Media LLC},
  author = {Zhang, J.-W. and Zhang, J.-Q. and Ding, G.-Y. and Li, J.-C. and Bu, J.-T. and Wang, B. and Yan, L.-L. and Su, S.-L. and Chen, L. and Nori, F. and {\"O}zdemir, {\c{S}}. K. and Zhou, F. and Jing, H. and Feng, M.},
  year = {2022},
  month = Oct,
}

@article{vonLindenfels2019,
  title = {Spin Heat Engine Coupled to a Harmonic-Oscillator Flywheel},
  volume = {123},
  pages = {080602},
  issn = {1079-7114},
  url = {https://doi.org/10.1103/PhysRevLett.123.080602},
  doi = {10.1103/PhysRevLett.123.080602},
  number = {8},
  journal = {Phys. Rev. Lett.},
  publisher = {American Physical Society (APS)},
  author = {von Lindenfels, D. and Gräb, O. and Schmiegelow, C. T. and Kaushal, V. and Schulz, J. and Mitchison, Mark T. and Goold, John and Schmidt-Kaler, F. and Poschinger, U. G.},
  year = {2019},
  month = Aug,
}

@article{Peterson2019,
  title = {Experimental Characterization of a Spin Quantum Heat Engine},
  volume = {123},
  pages = {240601},
  issn = {1079-7114},
  url = {https://doi.org/10.1103/PhysRevLett.123.240601},
  doi = {10.1103/PhysRevLett.123.240601},
  number = {24},
  journal = {Phys. Rev. Lett.},
  publisher = {American Physical Society (APS)},
  author = {Peterson, John P. S. and Batalhão, Tiago B. and Herrera, Marcela and Souza, Alexandre M. and Sarthour, Roberto S. and Oliveira, Ivan S. and Serra, Roberto M.},
  year = {2019},
  month = Dec,
}

@article{Aamir2025,
  title = {Thermally driven quantum refrigerator autonomously resets a superconducting qubit},
  volume = {21},
  issn = {1745-2481},
  url = {https://doi.org/10.1038/s41567-024-02708-5},
  doi = {10.1038/s41567-024-02708-5},
  number = {2},
  journal = {Nat. Phys.},
  publisher = {Springer Science and Business Media LLC},
  author = {Aamir, Mohammed Ali and Jamet Suria, Paul and Marín Guzmán, José Antonio and Castillo-Moreno, Claudia and Epstein, Jeffrey M. and Yunger Halpern, Nicole and Gasparinetti, Simone},
  year = {2025},
  month = Jan,
  pages = {318--323},
}

@article{Uusnkki2026,
  title = {Initial demonstration of a quantum heat engine based on dissipation-engineered superconducting circuits},
  volume = {17},
  pages = {6054},
  issn = {2041-1723},
  url = {https://doi.org/10.1038/s41467-026-72651-x},
  doi = {10.1038/s41467-026-72651-x},
  number = {1},
  journal = {Nat. Commun.},
  publisher = {Springer Science and Business Media LLC},
  author = {Uusnäkki, Tuomas and Mörstedt, Timm and Teixeira, Wallace and Rasola, Miika and Möttönen, Mikko},
  year = {2026},
  month = May,
}

@article{Davydova2022,
  title = {Universal {Josephson} diode effect},
  volume = {8},
  pages = {eabo0309},
  issn = {2375-2548},
  url = {https://doi.org/10.1126/sciadv.abo0309},
  doi = {10.1126/sciadv.abo0309},
  number = {23},
  journal = {Sci. Adv.},
  publisher = {American Association for the Advancement of Science (AAAS)},
  author = {Davydova, Margarita and Prembabu, Saranesh and Fu, Liang},
  year = {2022},
  month = jun,
}

@article{tenHaaf2025,
  title = {Observation of edge and bulk states in a three-site {Kitaev} chain},
  volume = {641},
  issn = {1476-4687},
  url = {https://doi.org/10.1038/s41586-025-08892-5},
  doi = {10.1038/s41586-025-08892-5},
  number = {8064},
  journal = {Nature},
  publisher = {Springer Science and Business Media LLC},
  author = {ten Haaf, Sebastiaan L. D. and Zhang, Yining and Wang, Qingzhen and Bordin, Alberto and Liu, Chun-Xiao and Kulesh, Ivan and Sietses, Vincent P. M. and Prosko, Christian G. and Xiao, Di and Thomas, Candice and Manfra, Michael J. and Wimmer, Michael and Goswami, Srijit},
  year = {2025},
  month = Apr,
  pages = {890--895},
}

@article{Bordin2026,
  title = {Probing {Majorana} localization of a phase-controlled three-site {Kitaev} chain with an additional quantum dot},
  volume = {17},
  pages = {2313},
  issn = {2041-1723},
  url = {https://doi.org/10.1038/s41467-026-68897-0},
  doi = {10.1038/s41467-026-68897-0},
  number = {1},
  journal = {Nat. Commun.},
  publisher = {Springer Science and Business Media LLC},
  author = {Bordin, Alberto and Bennebroek Evertsz', Florian J. and Roovers, Bart and Torres Luna, Juan D. and Huisman, Wietze D. and Zatelli, Francesco and Mazur, Grzegorz P. and ten Haaf, Sebastiaan L. D. and Badawy, Ghada and Bakkers, Erik P. A. M. and Liu, Chun-Xiao and Seoane Souto, Rubén and van Loo, Nick and Kouwenhoven, Leo P.},
  year = {2026},
  month = Feb,
}

@misc{RoussetZenou2025,
  doi = {10.48550/arXiv.2510.00305},
  eprint = {2510.00305},
  archivePrefix = {arXiv},
  primaryClass = {cond-mat.mes-hall},
  url = {https://arxiv.org/abs/2510.00305},
  author = {Rousset-Zenou, Raphael and Aparicio, Nicolas and Messelot, Simon and Schlosser, Rasmus D. and Bjergfelt, Martin and Renard, Julien and Hocevar, Moïra and Nygård, Jesper},
  title = {Gate-tunable {Josephson} parametric amplifiers based on semiconductor nanowires},
  publisher = {arXiv},
  year = {2025},
  copyright = {arXiv.org perpetual, non-exclusive license},
}

@article{Ueda2019,
  title = {Dominant nonlocal superconducting proximity effect due to electron-electron interaction in a ballistic double nanowire},
  volume = {5},
  pages = {eaaw2194},
  issn = {2375-2548},
  url = {https://doi.org/10.1126/sciadv.aaw2194},
  doi = {10.1126/sciadv.aaw2194},
  number = {10},
  journal = {Sci. Adv.},
  publisher = {American Association for the Advancement of Science (AAAS)},
  author = {Ueda, Kento and Matsuo, Sadashige and Kamata, Hiroshi and Baba, Shoji and Sato, Yosuke and Takeshige, Yuusuke and Li, Kan and Jeppesen, Sören and Samuelson, Lars and Xu, Hongqi and Tarucha, Seigo},
  year = {2019},
  month = Oct,
}

@article{Matsuo2022,
  title = {Observation of nonlocal {Josephson} effect on double {InAs} nanowires},
  volume = {5},
  pages = {221},
  issn = {2399-3650},
  url = {https://doi.org/10.1038/s42005-022-00994-0},
  doi = {10.1038/s42005-022-00994-0},
  number = {1},
  journal = {Commun. Phys.},
  publisher = {Springer Science and Business Media LLC},
  author = {Matsuo, Sadashige and Lee, Joon Sue and Chang, Chien-Yuan and Sato, Yosuke and Ueda, Kento and Palmstrøm, Christopher J. and Tarucha, Seigo},
  year = {2022},
  month = sep,
}

@article{Yuan2021,
  title = {Topological metals and finite-momentum superconductors},
  volume = {118},
  pages = {e2019063118},
  issn = {1091-6490},
  url = {https://doi.org/10.1073/pnas.2019063118},
  doi = {10.1073/pnas.2019063118},
  number = {3},
  journal = {Proc. Natl. Acad. Sci. U.S.A.},
  publisher = {National Academy of Sciences},
  author = {Yuan, Noah F. Q. and Fu, Liang},
  year = {2021},
  month = Jan,
}

@article{Yuan2022,
  title = {Supercurrent diode effect and finite-momentum superconductors},
  volume = {119},
  pages = {e2119548119},
  issn = {1091-6490},
  url = {https://doi.org/10.1073/pnas.2119548119},
  doi = {10.1073/pnas.2119548119},
  number = {15},
  journal = {Proc. Natl. Acad. Sci. U.S.A.},
  publisher = {National Academy of Sciences},
  author = {Yuan, Noah F. Q. and Fu, Liang},
  year = {2022},
  month = Apr,
}

@article{Aoyama2012,
  title     = {Model for Magnetic Flux Patterns Induced by the Influence of
               In-Plane Magnetic Fields on Spatially Inhomogeneous
               Superconducting Interfaces of {LaAlO$_3$}--{SrTiO$_3$} Bilayers},
  author    = {Aoyama, Kazushi and Sigrist, Manfred},
  journal   = {Phys. Rev. Lett.},
  volume    = {109},
  number    = {23},
  pages     = {237007},
  year      = {2012},
  month     = dec,
  publisher = {American Physical Society (APS)},
  issn      = {1079-7114},
  doi       = {10.1103/PhysRevLett.109.237007},
  url       = {https://doi.org/10.1103/PhysRevLett.109.237007},
}

@article{Chalopin2020,
  title = {Probing chiral edge dynamics and bulk topology of a synthetic {Hall} system},
  volume = {16},
  issn = {1745-2481},
  url = {https://doi.org/10.1038/s41567-020-0942-5},
  doi = {10.1038/s41567-020-0942-5},
  number = {10},
  journal = {Nat. Phys.},
  publisher = {Springer Science and Business Media LLC},
  author = {Chalopin, Thomas and Satoor, Tanish and Evrard, Alexandre and Makhalov, Vasiliy and Dalibard, Jean and Lopes, Raphael and Nascimbene, Sylvain},
  year = {2020},
  month = jun,
  pages = {1017--1021},
}

@article{Levy2010,
  title = {Strain-Induced Pseudo--Magnetic Fields Greater Than 300 Tesla in Graphene Nanobubbles},
  volume = {329},
  issn = {1095-9203},
  url = {https://doi.org/10.1126/science.1191700},
  doi = {10.1126/science.1191700},
  number = {5991},
  journal = {Science},
  publisher = {American Association for the Advancement of Science (AAAS)},
  author = {Levy, N. and Burke, S. A. and Meaker, K. L. and Panlasigui, M. and Zettl, A. and Guinea, F. and {Castro Neto}, A. H. and Crommie, M. F.},
  year = {2010},
  month = jul,
  pages = {544--547},
}

@article{Barczyk2024,
  title = {Observation of {Landau} levels and chiral edge states in photonic crystals through pseudomagnetic fields induced by synthetic strain},
  volume = {18},
  issn = {1749-4893},
  url = {https://doi.org/10.1038/s41566-024-01412-3},
  doi = {10.1038/s41566-024-01412-3},
  number = {6},
  journal = {Nat. Photonics},
  publisher = {Springer Science and Business Media LLC},
  author = {Barczyk, René and Kuipers, L. and Verhagen, Ewold},
  year = {2024},
  month = Apr,
  pages = {574--579},
}

@article{Wen2019,
  title = {Acoustic {Landau} quantization and quantum-{Hall}-like edge states},
  volume = {15},
  issn = {1745-2481},
  url = {https://doi.org/10.1038/s41567-019-0446-3},
  doi = {10.1038/s41567-019-0446-3},
  number = {4},
  journal = {Nat. Phys.},
  publisher = {Springer Science and Business Media LLC},
  author = {Wen, Xinhua and Qiu, Chunyin and Qi, Yajuan and Ye, Liping and Ke, Manzhu and Zhang, Fan and Liu, Zhengyou},
  year = {2019},
  month = Mar,
  pages = {352--356},
}

@article{Cheng2021,
  author = {Cheng, Qiang and Yan, Qing and Sun, Qing-Feng},
  title = {Spin-triplet superconductor--quantum anomalous {Hall} insulator--spin-triplet superconductor {Josephson} junctions: $0$--$\pi$ transition, $\phi_0$ phase, and switching effects},
  journal = {Phys. Rev. B},
  year = {2021},
  volume = {104},
  pages = {134514},
  issn = {2469-9969},
  url = {https://doi.org/10.1103/PhysRevB.104.134514},
  doi = {10.1103/PhysRevB.104.134514},
  number = {13},
  publisher = {American Physical Society (APS)},
  month = Oct,
}

@incollection{Landau1965,
  author = {Landau, L. D.},
  title = {Diamagnetism of metals},
  booktitle = {Collected Papers of L. D. Landau},
  editor = {ter Haar, D.},
  publisher = {Pergamon Press},
  address = {Oxford},
  year = {1965},
  pages = {31--38},
  doi = {10.1016/B978-0-08-010586-4.50009-2},
  note = {Originally published in Z. Phys. 64, 629--637 (1930)},
}

@article{Halperin1982,
  title = {Quantized {Hall} conductance, current-carrying edge states, and the existence of extended states in a two-dimensional disordered potential},
  volume = {25},
  issn = {0163-1829},
  url = {https://doi.org/10.1103/PhysRevB.25.2185},
  doi = {10.1103/PhysRevB.25.2185},
  number = {4},
  journal = {Phys. Rev. B},
  publisher = {American Physical Society (APS)},
  author = {Halperin, B. I.},
  year = {1982},
  month = Feb,
  pages = {2185--2190},
}

@article{Thouless1982,
  title = {Quantized {Hall} Conductance in a Two-Dimensional Periodic Potential},
  volume = {49},
  issn = {0031-9007},
  url = {https://doi.org/10.1103/PhysRevLett.49.405},
  doi = {10.1103/PhysRevLett.49.405},
  number = {6},
  journal = {Phys. Rev. Lett.},
  publisher = {American Physical Society (APS)},
  author = {Thouless, D. J. and Kohmoto, M. and Nightingale, M. P. and den Nijs, M.},
  year = {1982},
  month = Aug,
  pages = {405--408},
}

@article{Guinea2009,
  title = {Energy gaps and a zero-field quantum {Hall} effect in graphene by strain engineering},
  volume = {6},
  issn = {1745-2481},
  url = {https://doi.org/10.1038/nphys1420},
  doi = {10.1038/nphys1420},
  number = {1},
  journal = {Nat. Phys.},
  publisher = {Springer Science and Business Media LLC},
  author = {Guinea, F. and Katsnelson, M. I. and Geim, A. K.},
  year = {2010},
  month = jan,
  pages = {30--33},
}

@article{Rechtsman2012,
  title = {Strain-induced pseudomagnetic field and photonic {Landau} levels in dielectric structures},
  volume = {7},
  issn = {1749-4893},
  url = {https://doi.org/10.1038/nphoton.2012.302},
  doi = {10.1038/nphoton.2012.302},
  number = {2},
  journal = {Nat. Photonics},
  publisher = {Springer Science and Business Media LLC},
  author = {Rechtsman, Mikael C. and Zeuner, Julia M. and Tünnermann, Andreas and Nolte, Stefan and Segev, Mordechai and Szameit, Alexander},
  year = {2013},
  month = feb,
  pages = {153--158},
}

@article{Brendel2017,
  title = {Pseudomagnetic fields for sound at the nanoscale},
  volume = {114},
  pages = {E3390--E3395},
  issn = {1091-6490},
  url = {https://doi.org/10.1073/pnas.1615503114},
  doi = {10.1073/pnas.1615503114},
  number = {17},
  journal = {Proc. Natl. Acad. Sci. U.S.A.},
  publisher = {National Academy of Sciences},
  author = {Brendel, Christian and Peano, Vittorio and Painter, Oskar J. and Marquardt, Florian},
  year = {2017},
  month = Apr,
}

@article{Kwon2003,
  title = {Fractional ac {Josephson} effect in p- and d-wave superconductors},
  volume = {37},
  issn = {1434-6036},
  url = {https://doi.org/10.1140/epjb/e2004-00066-4},
  doi = {10.1140/epjb/e2004-00066-4},
  number = {3},
  journal = {Eur. Phys. J. B},
  publisher = {Springer Science and Business Media LLC},
  author = {Kwon, H.-J. and Sengupta, K. and Yakovenko, V. M.},
  year = {2004},
  month = Feb,
  pages = {349--361},
}

@article{Andreev1966,
  author = {Andreev, A. F.},
  title = {Electron Spectrum of the Intermediate State of Superconductors},
  journal = {Sov. Phys. JETP},
  volume = {22},
  number = {2},
  pages = {455--458},
  year = {1966},
  url = {https://www.jetp.ras.ru/cgi-bin/dn/e_022_02_0455.pdf},
}

@article{Kulik1970,
  author = {Kulik, I. O.},
  title = {Macroscopic Quantization and the Proximity Effect in {S-N-S} Junctions},
  journal = {Sov. Phys. JETP},
  volume = {30},
  number = {5},
  pages = {944--950},
  year = {1970},
  url = {https://www.jetp.ras.ru/cgi-bin/dn/e_030_05_0944.pdf},
}

@article{Bardeen1957,
  title = {Theory of Superconductivity},
  volume = {108},
  issn = {0031-899X},
  url = {https://doi.org/10.1103/PhysRev.108.1175},
  doi = {10.1103/PhysRev.108.1175},
  number = {5},
  journal = {Phys. Rev.},
  publisher = {American Physical Society (APS)},
  author = {Bardeen, J. and Cooper, L. N. and Schrieffer, J. R.},
  year = {1957},
  month = Dec,
  pages = {1175--1204},
}

@article{Zazunov2005,
  title = {Dynamics and phonon-induced decoherence of {Andreev} level qubit},
  volume = {71},
  pages = {214505},
  issn = {1550-235X},
  url = {https://doi.org/10.1103/PhysRevB.71.214505},
  doi = {10.1103/PhysRevB.71.214505},
  number = {21},
  journal = {Phys. Rev. B},
  publisher = {American Physical Society (APS)},
  author = {Zazunov, A. and Shumeiko, V. S. and Wendin, G. and Bratus', E. N.},
  year = {2005},
  month = jun,
}

@article{Whitney2014,
  title = {Most Efficient Quantum Thermoelectric at Finite Power Output},
  volume = {112},
  pages = {130601},
  issn = {1079-7114},
  url = {https://doi.org/10.1103/PhysRevLett.112.130601},
  doi = {10.1103/PhysRevLett.112.130601},
  number = {13},
  journal = {Phys. Rev. Lett.},
  publisher = {American Physical Society (APS)},
  author = {Whitney, Robert S.},
  year = {2014},
  month = Apr,
}

@article{Vischi2019,
  title = {Thermodynamic cycles in {Josephson} junctions},
  volume = {9},
  pages = {3238},
  issn = {2045-2322},
  url = {https://doi.org/10.1038/s41598-019-40202-8},
  doi = {10.1038/s41598-019-40202-8},
  number = {1},
  journal = {Sci. Rep.},
  publisher = {Springer Science and Business Media LLC},
  author = {Vischi, Francesco and Carrega, Matteo and Virtanen, Pauli and Strambini, Elia and Braggio, Alessandro and Giazotto, Francesco},
  year = {2019},
  month = Mar,
}

@article{Scharf2020,
  title = {Topological {Josephson} heat engine},
  volume = {3},
  pages = {198},
  issn = {2399-3650},
  url = {https://doi.org/10.1038/s42005-020-00463-6},
  doi = {10.1038/s42005-020-00463-6},
  number = {1},
  journal = {Commun. Phys.},
  publisher = {Springer Science and Business Media LLC},
  author = {Scharf, Benedikt and Braggio, Alessandro and Strambini, Elia and Giazotto, Francesco and Hankiewicz, Ewelina M.},
  year = {2020},
  month = Nov,
}

@article{Grushin2016,
  title = {Inhomogeneous {Weyl} and {Dirac} Semimetals: Transport in Axial Magnetic Fields and {Fermi} Arc Surface States from Pseudo-{Landau} Levels},
  volume = {6},
  pages = {041046},
  issn = {2160-3308},
  url = {https://doi.org/10.1103/PhysRevX.6.041046},
  doi = {10.1103/PhysRevX.6.041046},
  number = {4},
  journal = {Phys. Rev. X},
  publisher = {American Physical Society (APS)},
  author = {Grushin, Adolfo G. and Venderbos, Jörn W. F. and Vishwanath, Ashvin and Ilan, Roni},
  year = {2016},
  month = Dec,
}

@article{Pientka2013,
  title = {Signatures of topological phase transitions in mesoscopic superconducting rings},
  volume = {15},
  issn = {1367-2630},
  url = {https://doi.org/10.1088/1367-2630/15/2/025001},
  doi = {10.1088/1367-2630/15/2/025001},
  number = {2},
  journal = {New J. Phys.},
  publisher = {IOP Publishing},
  author = {Pientka, Falko and Romito, Alessandro and Duckheim, Mathias and Oreg, Yuval and von Oppen, Felix},
  year = {2013},
  month = Feb,
  pages = {025001},
}

@article{Jauho1994,
  title = {Time-dependent transport in interacting and noninteracting resonant-tunneling systems},
  volume = {50},
  issn = {1095-3795},
  url = {https://doi.org/10.1103/PhysRevB.50.5528},
  doi = {10.1103/PhysRevB.50.5528},
  number = {8},
  journal = {Phys. Rev. B},
  publisher = {American Physical Society (APS)},
  author = {Jauho, Antti-Pekka and Wingreen, Ned S. and Meir, Yigal},
  year = {1994},
  month = Aug,
  pages = {5528--5544},
}

@article{Fu2009,
  title = {Josephson current and noise at a superconductor/quantum-spin-{Hall}-insulator/superconductor junction},
  volume = {79},
  issn = {1550-235X},
  url = {https://doi.org/10.1103/PhysRevB.79.161408},
  doi = {10.1103/PhysRevB.79.161408},
  number = {16},
  journal = {Phys. Rev. B},
  publisher = {American Physical Society (APS)},
  author = {Fu, Liang and Kane, C. L.},
  year = {2009},
  month = Apr,
  pages = {161408(R)},
}

@article{Stafford2016,
  title = {Local temperature of an interacting quantum system far from equilibrium},
  volume = {93},
  issn = {2469-9969},
  url = {https://doi.org/10.1103/PhysRevB.93.245403},
  doi = {10.1103/PhysRevB.93.245403},
  number = {24},
  journal = {Phys. Rev. B},
  publisher = {American Physical Society (APS)},
  author = {Stafford, Charles A.},
  year = {2016},
  month = Jun,
  pages = {245403},
}

@article{Scharf2021,
  title = {Thermodynamics in topological {Josephson} junctions},
  volume = {3},
  issn = {2643-1564},
  url = {https://doi.org/10.1103/PhysRevResearch.3.033062},
  doi = {10.1103/PhysRevResearch.3.033062},
  number = {3},
  journal = {Phys. Rev. Research},
  publisher = {American Physical Society (APS)},
  author = {Scharf, Benedikt and Braggio, Alessandro and Strambini, Elia and Giazotto, Francesco and Hankiewicz, Ewelina M.},
  year = {2021},
  month = jul,
  pages = {033062},
}

\end{document}